\documentclass[lettersize,journal]{IEEEtran}
\usepackage{cite}
\usepackage{amsmath,amssymb}
\usepackage{graphicx}
\usepackage{booktabs}
\usepackage{array}
\usepackage{makecell}
\usepackage{placeins}
\usepackage[hyphens]{url}
\usepackage{balance}
\usepackage[T1]{fontenc}
\usepackage[utf8]{inputenc}
\usepackage[hidelinks]{hyperref}

\usepackage{enumitem} 
\newlist{parenenum}{enumerate}{1}
\setlist[parenenum]{
  label=(\arabic*),        
  labelwidth=1.5em,         
  leftmargin=2em,          
  align=left,             
  noitemsep,               
}
\begin{document}
\title{Panoramic 3D Gaussian Splatting Compression via Spherical RD-Guided SH Reallocation}

\author{Yunxiang Yang, Linwei Zhu, \IEEEmembership{Senior Member, IEEE}, Wenhui Wu, \IEEEmembership{Member, IEEE}, Guanghui Yue, \IEEEmembership{Senior Member, IEEE}, and Patrick Le Callet, \IEEEmembership{Fellow, IEEE}

\thanks{Corresponding author: Linwei Zhu.}
\thanks{Yunxiang Yang is with the Southern University of Science and Technology, Shenzhen 518055, China and also with the Shenzhen University of Advanced Technology, Shenzhen 518107, China (e-mail: yx.yang7@siat.ac.cn). }
\thanks{Linwei Zhu is with the Shenzhen Key Laboratory of Computer Vision and Pattern Recognition, Shenzhen Institutes of Advanced Technology, Chinese Academy of Sciences, Shenzhen 518055, China (e-mail: lw.zhu@siat.ac.cn).}
\thanks{Wenhui Wu is with the College of Electronics and Information Engineering, Shenzhen University, Shenzhen 518060, China (e-mail: wuwenhui@szu.edu.cn).}
\thanks{Guanghui Yue is with the School of Biomedical Engineering, Shenzhen University Medical School, Shenzhen University, Shenzhen 518060 (e-mail: yueguanghui@szu.edu.cn).}
\thanks{Patrick Le Callet is with the Polytech Nantes, Universite de Nantes, 44306 Nantes, France (e-mail: patrick.lecallet@univ-nantes.fr).}
}

\maketitle
\begin{abstract}
Panoramic 3D Gaussian Splatting (3DGS) enables efficient 360° novel view synthesis but brings substantial storage and transmission challenges. Existing Spherical Harmonic (SH) capacity allocation schemes that solely rely on coefficient energy fail to capture panoramic rendering contributions. Furthermore, the non-uniform sampling of EquiRectangular Projection (ERP) leads to distortion mismatch between the pixel and spherical domains. To address these issues, we propose the first dedicated compression framework for panoramic 3DGS with native ERP rendering, where panoramic rendering characteristics are explicitly considered in compression. We develop a Rate-Distortion (RD) guided SH capacity reallocation strategy tailored for panoramic scenarios, which performs reversible SH-band swaps within an offline closed-loop pipeline. In particular, we incorporate spherical weighting into the RD objective to compensate for the ERP-induced domain mismatch, wherein reconstruction errors are weighted by the spherical footprint. Experiments over 43 panoramic scenes  show that the complete pipeline dominates existing 3DGS compression methods. The proposed scheme achieves 11.02\% bit savings in terms of WS-PSNR relative to energy-based SH allocation. The source code is available at https://github.com/PPMYfly/SCP-GS.
\end{abstract}


\section{Introduction}
3D Gaussian Splatting (3DGS)~\cite{10870258,11449264} represents scenes as explicit Gaussian primitives and delivers real-time high-fidelity novel-view synthesis \cite{8416728}. The original and most follow-up methods are designed for perspective images with limited fields of view. In contrast, panoramic imaging captures the full surrounding environment in a single frame and naturally supports 360$^\circ$ omnidirectional viewing, which is attractive for egocentric navigation and immersive VR applications~\cite{bertel2020,huang2022,11488318}. Recent OmniGS~\cite{li2025} extends 3DGS to native EquiRectangular Projection (ERP) panoramic rendering, removing the need for cube-map rectification or tangent-plane approximation and paving the way for panoramic radiance field reconstruction.

Nevertheless, panoramic 3DGS \cite{11617316} inherits and exacerbates the storage and transmission problems of 3DGS. To faithfully represent spherical scenes, panoramic reconstruction typically requires a large set of Gaussian primitives together with full attribute parameters, creating heavy storage and transmission challenges.

Existing works advance 3DGS efficiency along compression. Representative approaches including LightGaussian~\cite{fan2024}, MesonGS~\cite{xie2024}, HAC++~\cite{chen2025hac}, PCGS~\cite{chen2026pcgs}, RDO-Gaussian~\cite{wang2024}, POTR~\cite{11488619}, FCGS~\cite{11367770} and SHAC~\cite{11419127} achieve notable bitrate savings via Gaussian pruning, attribute transformation, vector quantization, entropy coding and low-rank modeling of Spherical Harmonic (SH) coefficients. These approaches, however, are developed under the assumption of perspective rendering and uniform pixel distortion weighting, and do not account for the unique geometric and sampling characteristics of panoramic representation.

\begin{figure*}[!t]
\centering
\includegraphics[width=0.9\textwidth]{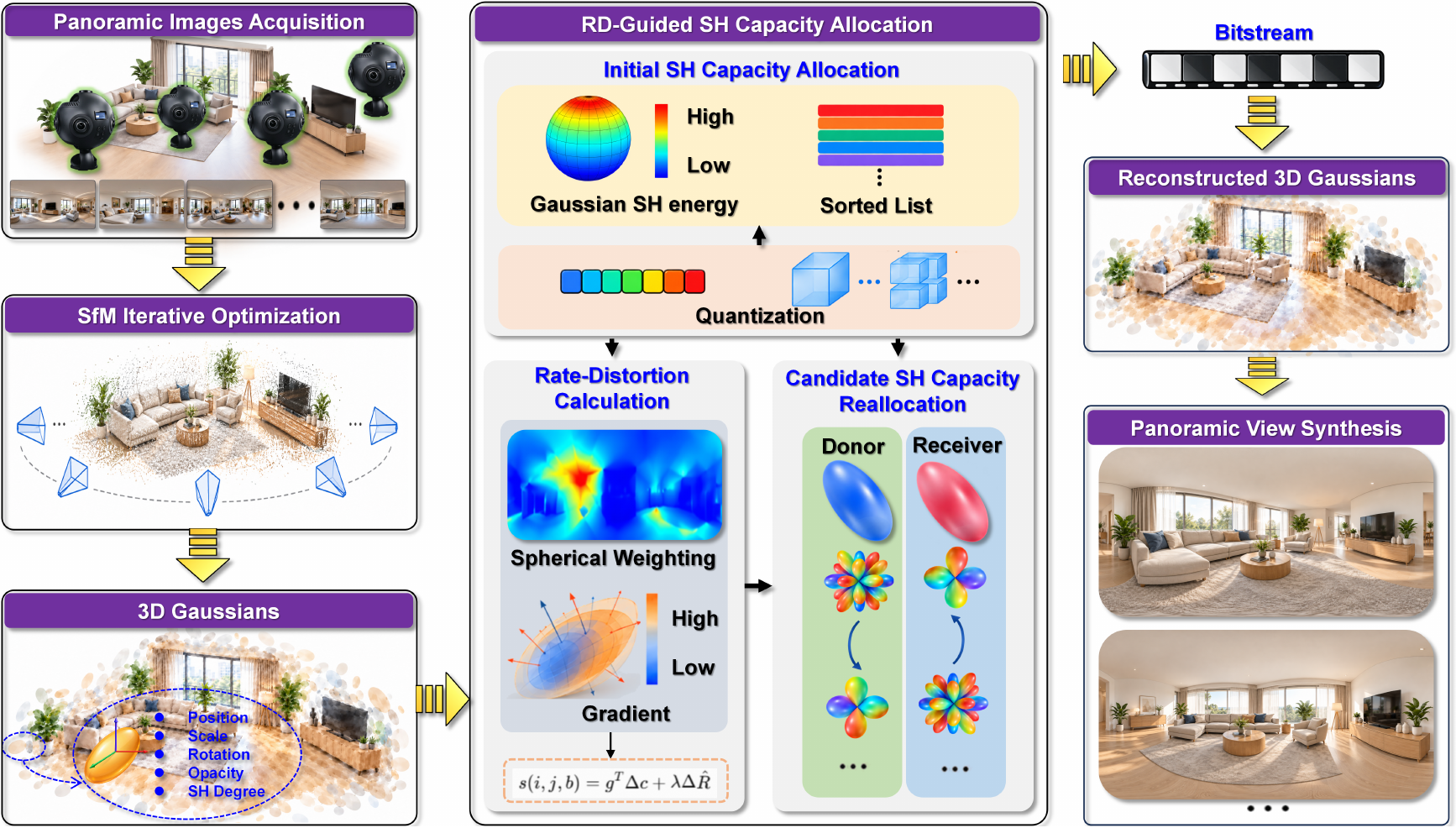}
\caption{Overview of the proposed panoramic 3DGS compression framework.}
\label{fig:method}
\end{figure*}

Two critical gaps remain when migrating these strategies to panoramic 3DGS compression. First, SH coefficients constitute the primary carrier of view-dependent appearance information. Existing SH compression schemes exploit intrinsic redundancy such as low-rank structure, yet they do not reallocate the SH bit budget according to each Gaussian’s contribution to spherical-domain rendering~\cite{11419127,wang2024}. Reliance on static attribute statistics makes it difficult to identify the Gaussians that dominate panoramic reconstruction fidelity, which inevitably yields suboptimal Rate-Distortion (RD) trade-offs. Second, ERP induces non-uniform sampling over the sphere, with severe oversampling near the poles. As established in prior 360° video quality evaluation~\cite{sun2017}, pixel-uniform error metrics fail to reflect the spherical distortion perceived by users. Directly optimizing the RD loss on raw pixels therefore misguides compression decisions tailored for panoramic scenes.

To fill these coupled gaps, this work proposes a spherical RD guided compression framework for panoramic 3DGS. 
The main contributions of this work are summarized as follows.
\begin{parenenum}
\item To the best of our knowledge, this is the first dedicated compression framework for panoramic 3DGS with native ERP rendering, which explicitly incorporates panoramic rendering properties into compression.
\item We develop a RD-guided SH capacity reallocation strategy tailored for panoramic scenes, implementing reversible SH-band swaps within an offline closed-loop pipeline.
\item We introduce spherical weighting into the RD objective to mitigate the pixel-to-spherical domain distortion mismatch arising from non-uniform sampling, where reconstruction errors are weighted by spherical footprint.
\end{parenenum}

\section{Proposed Panoramic 3DGS Compression}

\subsubsection{Overview of the Framework}
As illustrated in Fig.~\ref{fig:method}, our dedicated compression framework for panoramic 3DGS takes ERP panoramas as input and reconstructs the 3D Gaussian scene via SfM iterative optimization prior to coding. The encoder compresses geometric primitives using quantization, Morton ordering, and G-PCC, while SH appearance attributes are encoded with adaptive SH degrees.
Within this offline pipeline, our optimization iteratively swaps SH bands to redistribute the available representation capacity. Each candidate adjustment is evaluated using rendering-derived gradients and examined under the bitrate constraint.
Since ERP introduces non-uniform sampling, raw pixel-domain metrics fail to faithfully reflect the true spherical reconstruction quality. We thus weight reconstruction errors by each Gaussian’s spherical footprint in the RD formulation, aligning distortion metric with the spherical domain.


\subsubsection{Problem Formulation}
We optimize the SH degrees of Gaussians to minimize panoramic rendering distortion subject to a bitrate budget constraint, which is formulated as
\begin{equation}
\resizebox{\dimexpr\columnwidth-2.5em\relax}{!}{$\displaystyle
\min_{\boldsymbol{\ell}} D_{\mathrm{sph}}\left(\mathbb{R}_{\mathrm{ERP}}(\widehat G(\boldsymbol{\ell})),\mathbb{R}_{\mathrm{ERP}}( G(\boldsymbol{\ell}))\right),
\quad \mathrm{s.t.}\; R(\boldsymbol{\ell})\leq R_{\max},
$}
\end{equation}
where \(\boldsymbol{\ell}=(\ell_1,\ldots,\ell_N)\) denotes the SH degree configuration across all Gaussians, with \(\ell_i\in\{0,\ldots,L\}\). Here, \(L\leq3\) is the maximum native SH degree shared by all Gaussians, \(\widehat G(\boldsymbol{\ell})\) and \( G(\boldsymbol{\ell})\) stand for the compressed and uncompressed Gaussian representations, \(\mathbb{R}_{\mathrm{ERP}}(\cdot)\) denotes ERP panoramic rendering. Moreover, \(D_{\mathrm{sph}}\) refers to our spherical-area-weighted rendering distortion, \(R(\boldsymbol{\ell})\) is the resulting bitrate of the compressed 3DGS, and \(R_{\max}\) denotes the target bitrate budget.
Directly solving this optimization is computationally expensive since SH degrees are discrete variables; evaluating distortion and actual bitrate requires panoramic rendering and full encoding, respectively. Accordingly, following our pipeline, we initialize SH degrees from coefficient energy, then screen favorable reallocation candidates using spherical rendering gradients and conditional entropy estimates. Selected candidates are further verified via full rendering and complete encoding.

\subsubsection{Initial SH Capacity Allocation}
We first compute the SH band energy for each Gaussian. Let \(E_{i,b}=\|\mathbf c_{i,b}\|_2^2\) denote the source coefficient energy of SH band \(b\) belonging to Gaussian \(i\). The energy of discarded bands acts as a distortion proxy, while the estimated bits consumed by retained SH coefficients and degree signaling constitute a rate proxy. The same allocation rule applies to all Gaussians, and the initial SH degree is obtained by
\begin{equation}
\ell_i^{(0)}
=
\operatorname*{arg\,min}_{k\in\{0,\ldots,L\}}
\left[
\sum_{b=k+1}^{L}E_{i,b}
+
\mu\bigl(pS(k)+h_i(k)\bigr)
\right],
\end{equation}
where \(S(k)\in\{0,9,24,45\}\) is the total count of non-DC SH scalar coefficients kept up to degree \(k\), \(p\) denotes the shared per-coefficient bit-cost estimate, and \(h_i(k)\) stands for the estimated bit overhead to signal the selected SH degree. The scene-wise energy normalization factor is encapsulated in \(\mu\), which governs the RD trade-off. Its value is found via binary search to meet a preset initial SH capacity target.
Once the initial degree assignment finishes, all Gaussians go through full encoding, and the resulting bitrate sets the budget \(R_{\max}\) for the subsequent SH capacity reallocation stage.

\subsubsection{Rate-Distortion Calculation}
At each iteration, the current compressed Gaussians are first rendered by the panoramic renderer.
To compensate for the nonuniform spherical area associated with ERP pixels at different latitudes, we quantify rendering distortion using spherical weighted error
\begin{equation}
D_{\mathrm{sph}}
=
\frac{1}{|\mathcal V|}
\sum_{v\in\mathcal V}
\frac{
\sum_{y,x}w_y
\left\|
\widehat{\textbf{I}}_v(y,x)-\textbf{I}_v^{\mathrm{ref}}(y,x)
\right\|_2^2
}{
3W\sum_yw_y
},
\end{equation}
where \(\mathcal V\) denotes the set of optimization viewpoints, \(\widehat{\textbf{I}}_v\) and \(\textbf{I}_v^{\mathrm{ref}}\) are the panoramic renderings of the compressed and source scenes, respectively, and \(W\) and \(H\) are the image width and height. The spherical weight is defined as \(w_y=\cos\varphi_y\), with \(\varphi_y=\pi((y+1/2)/H-1/2)\), such that each pixel error contributes to distortion proportionally to its corresponding spherical footprint.
We then compute the gradient of this spherical distortion with respect to the SH band coefficients of each Gaussian via backpropagation
\begin{equation}
\mathbf g_{i,b}
=
\frac{\partial D_{\mathrm{sph}}}
{\partial\widehat{\mathbf c}_{i,b}}.
\end{equation}
For inactive SH bands, coefficients are zeroed while their gradient paths are preserved. This enables us to estimate the potential distortion variation induced by reactivating those bands. Let \(\mathbf c^q_{i,b}\) denote the quantized SH coefficients of band \(b\), and \(r_i(k)\) be the entropy-model-estimated rate accounting for both attribute bits and degree signaling overhead of Gaussian \(i\) at SH degree \(k\). Adding band \(b\) to a receiver Gaussian \(i\) yields \(\Delta\mathbf c_{i,b}^{+}=\mathbf c^q_{i,b}\) and \(\Delta\widehat R_{i,b}^{+}=r_i(b)-r_i(b-1)\), whereas removing band \(b\) from a donor Gaussian \(j\) yields \(\Delta\mathbf c_{j,b}^{-}=-\mathbf c^q_{j,b}\) and \(\Delta\widehat R_{j,b}^{-}=r_j(b-1)-r_j(b)\).

To pursue favorable SH reallocation, we aim to minimize the RD cost \(\Delta\mathcal L = \Delta D_{\mathrm{sph}}+\lambda_t\Delta\widehat R\), where \(\Delta D_{\mathrm{sph}}\) and \(\Delta\widehat R\) stand for the resulting rendering distortion change and estimated rate change, respectively. The minimization is performed over valid candidate swaps subject to SH-degree constraints. Exact distortion evaluation for every candidate incurs prohibitive computation, so we adopt the first-order approximation \(\Delta D_{\mathrm{sph}}\approx\mathbf g^{\mathsf T}\Delta\mathbf c\). The RD score becomes
\begin{equation}
\begin{aligned}
s_{i,b}^{+}
&=
\mathbf g_{i,b}^{\mathsf T}\mathbf c^q_{i,b}
+\lambda_t[r_i(b)-r_i(b-1)]\\
&=\mathbf g_{i,b}^{\mathsf T}\Delta\mathbf c_{i,b}^{+}
+\lambda_t\Delta\widehat R_{i,b}^{+},\\
s_{j,b}^{-}
&=
-\mathbf g_{j,b}^{\mathsf T}\mathbf c^q_{j,b}
+\lambda_t[r_j(b-1)-r_j(b)]\\
&=\mathbf g_{j,b}^{\mathsf T}\Delta\mathbf c_{j,b}^{-}
+\lambda_t\Delta\widehat R_{j,b}^{-},
\end{aligned}
\end{equation}
with
\begin{equation}
\lambda_t
=
\frac{D_{\mathrm{sph}}}{\max(\widehat R_t,1)},
\qquad
\widehat R_t=\sum_i r_i(\ell_i).
\end{equation}

Combining the receiver and donor terms, the score for an SH capacity swap between two Gaussians
\begin{equation}
s(i,j,b)=s_{i,b}^{+}+s_{j,b}^{-}=\mathbf g^{\mathsf T}\Delta\mathbf c+\lambda_t\Delta\widehat R,
\end{equation}
where \(\mathbf g=[\mathbf g_{i,b}^{\mathsf T},\mathbf g_{j,b}^{\mathsf T}]^{\mathsf T}\), \(\Delta\mathbf c=[(\Delta\mathbf c_{i,b}^{+})^{\mathsf T},(\Delta\mathbf c_{j,b}^{-})^{\mathsf T}]^{\mathsf T}\), and \(\Delta\widehat R=\Delta\widehat R_{i,b}^{+}+\Delta\widehat R_{j,b}^{-}\). Here, \(\Delta\mathbf c\) and \(\Delta\widehat R\) collectively represent the coefficient adjustment and estimated rate variation of the candidate swap. This score integrates the first-order distortion approximation and conditional rate estimate; a lower score indicates a more promising RD tradeoff.

\subsubsection{Candidate SH Capacity Reallocation} 
For each SH band \(b\in\{1,2,3\}\), we construct separate sets of eligible receivers and donors subject to SH degree constraints. Specifically, a receiver \(i\) must have a current degree of \(\ell_i=b-1\), with its source Gaussian supporting band \(b\), whereas a donor \(j\) must have a current degree of \(\ell_j=b\).

Receivers and donors are independently sorted in ascending order according to their scores, \(s_{i,b}^{+}\) and \(s_{j,b}^{-}\). At most \(K\) candidates are retained from each set and paired according to their ranking positions, yielding up to \(K\) candidate pairs per band. Only pairs satisfying \(s(i,j,b)<0\) are selected for provisional SH degree reallocation. This rank-based pairing strategy approximately minimizes the predicted RD cost without exhaustively evaluating all feasible donor-receiver combinations,
$\ell_i:b-1\rightarrow b$, $\ell_j:b\rightarrow b-1$.

The receiver gains one SH band, while the donor discards the same band. SH bands are processed sequentially in ascending degree order, and each Gaussian is allowed to participate in at most one reallocation per iteration. This preserves the SH prefix constraint, the Gaussian count at each SH degree, and the total number of retained SH coefficients. All selected candidate pairs are then combined into a single SH reallocation proposal for joint validation.

\begin{figure}[!t]
\centering
\includegraphics[width=0.96\columnwidth]{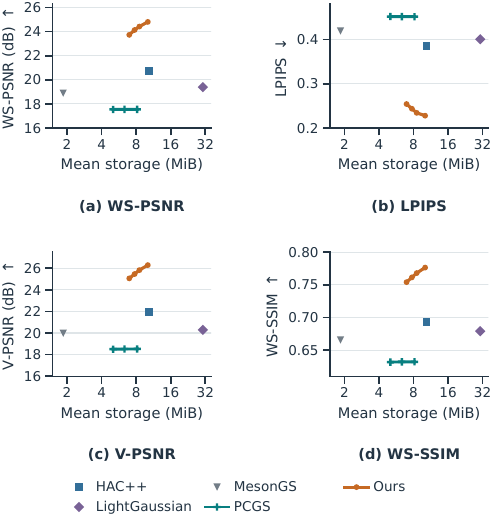}
\caption{Rate-distortion comparison with the state-of-the-art works. Since the storage ranges do not overlap, Bj\o{}ntegaard Delta metrics against these methods cannot be computed reliably, and we report point-wise dominance.}
\label{fig:system}
\end{figure}

\begin{figure*}[!t]
\centering
\includegraphics[width=1\textwidth]{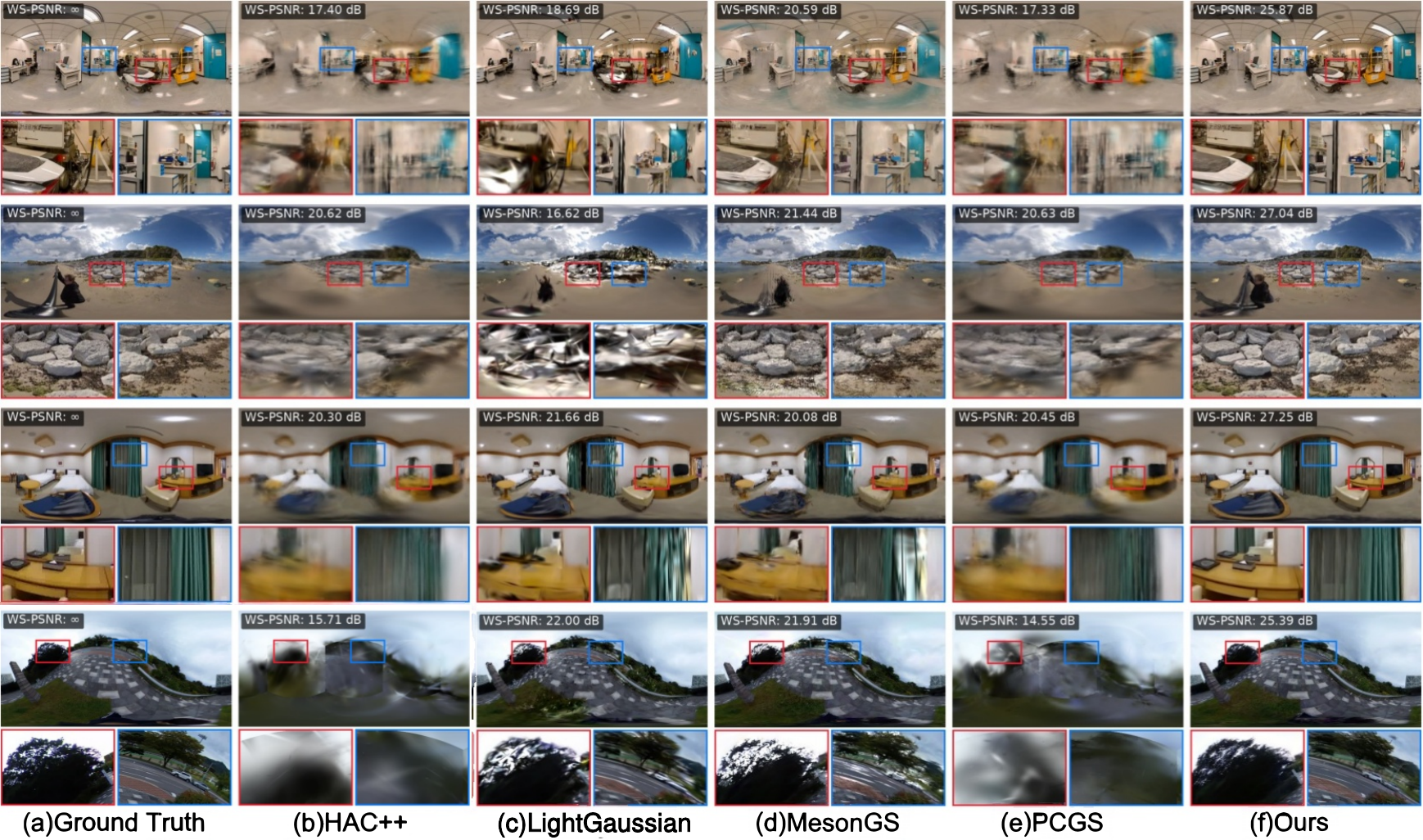}
\caption{Visual comparison with the state-of-the-art works. More details can be found at https://ppmyfly.github.io/SCP-GS-Project/.}
\label{fig:comparison}
\end{figure*}

\subsubsection{Closed-Loop Iteration}
The selected reallocation candidate is tentatively applied to the current Gaussians, which are then re-rendered under the same viewpoints to yield the updated spherical distortion.
The constrained RD problem in Eq. (1) can be expressed via the Lagrangian form
\begin{equation}
\mathcal L(\boldsymbol{\ell})
=
D_{\mathrm{sph}}(\boldsymbol{\ell})
+\lambda\bigl[R(\boldsymbol{\ell})-R_{\max}\bigr].
\label{eq:final_validation}
\end{equation}
Here, \(D_{\mathrm{sph}}(\boldsymbol{\ell})\) refers to the spherical rendering distortion defined in Eq. (1), and \(\lambda\) governs the trade-off between distortion and bitrate.
Our discrete SH-band swaps seek desirable operating points approximately by leveraging the first-order scores from Eq. (7).
A candidate swap is finally accepted only when it achieves a lower \(\mathcal L(\boldsymbol{\ell})\).
Otherwise, this tentative update is rolled back, and the SH degree configuration from the last accepted iteration is restored. If a candidate violates the bitrate budget, other alternatives can be examined within the remaining iteration budget.
The optimization runs for at most two iterations and terminates early when no candidates with negative scores exist or when re-rendering cannot further reduce the spherical distortion. All SH capacity reallocation and closed-loop validation steps take place during offline encoding and introduce no runtime overhead.

\section{Experiments}

We evaluate our method on 43 scenes from four panoramic datasets, i.e., 360Roam\cite{huang2022}, OmniPhotos\cite{bertel2020}, OmniScenes\cite{kim2021}, and EgoNeRF-Ricoh360\cite{choi2023}. Experiments are conducted on an NVIDIA RTX 3090 GPU, with panoramic rendering at $1920\times960$. Our encoder uses 20-bit geometry quantization and four base attribute bit-width settings, $q\in\{8,9,10,12\}$. For each SH band, the candidate is set to \(K=2048\).
We compare our method with LightGaussian\cite{fan2024}, MesonGS\cite{xie2024}, HAC++\cite{chen2025hac}, and PCGS\cite{chen2026pcgs}. 
LightGaussian and MesonGS are post-training methods. HAC++ is anchor-based and trained end-to-end, while PCGS is an end-to-end progressive compression approach compatible with anchor representations.
The quality is evaluated by WS-PSNR~\cite{sun2017}, LPIPS\cite{8578166}, V-PSNR\cite{7328056}, and WS-SSIM\cite{8652269}, against with the ground truth. 

\subsubsection{Rate-Distortion Performance}
Fig.~\ref{fig:system} compares the RD performance of the proposed method with HAC++, LightGaussian, MesonGS, and PCGS across 43 panoramic scenes. As the storage cost increases, our method consistently improves across all four quality metrics. Compared with HAC++ and LightGaussian, our method achieves higher reconstruction quality with lower storage at the evaluated operating points. Although MesonGS and PCGS achieve smaller storage sizes at certain points, their reconstruction quality is substantially lower than that of our method. These results demonstrate the favorable RD performance of the proposed panoramic 3DGS compression framework.

\begin{table}[!t]
\centering
\caption{Computational Complexity Comparison}
\label{tab:memory_cost}
\footnotesize
\begin{tabular}{@{}|l|c|c|c|c|@{}}
\hline
Method & \makecell{Enc. time\\(s) $\downarrow$} & \makecell{Dec. time\\(s) $\downarrow$} & \makecell{Max. GPU\\(GiB) $\downarrow$} & \makecell{FPS\\$\uparrow$} \\
\hline
HAC++ \cite{chen2025hac}& 16.90 & 19.57 & 16.73 & 27.9 \\
LightGaussian\cite{fan2024} & 101.90 & 0.74 & 12.94 & 10.2 \\
MesonGS\cite{xie2024} & 25.48 & \textbf{0.563} & \textbf{12.31} & 41.7 \\
PCGS\cite{chen2026pcgs} & \textbf{11.19} & 20.74 & 20.53 & 33.1 \\
\hline
Ours & 194.65 & 18.08 & 13.71 & \textbf{100.5} \\
\hline
\end{tabular}
\end{table}

\subsubsection{Visual Comparison}
Fig.~\ref{fig:comparison} presents visual comparisons of panoramic reconstructions, where the red and blue boxes indicate regions selected for enlarged visualization. Compared with HAC++, LightGaussian, MesonGS, and PCGS, our method better preserves fine textures and structural details, particularly in regions containing rocks, curtains, and foliage, while reducing visible blurring and reconstruction artifacts. These visual improvements are consistent with the higher WS-PSNR values observed in the corresponding scenes, further demonstrating the effectiveness in panoramic reconstruction.

\subsubsection{Computational Complexity}
Table~\ref{tab:memory_cost} compares the encoding time, decoding time, maximum GPU memory consumption, and rendering speed (FPS) of different methods.
Our method requires 194.65s for encoding, longer than the competing methods, as its encoding pipeline involves additional offline rendering and closed-loop validation. The independent decoding time is 18.08s, slightly shorter than HAC++ (19.57s) and PCGS (20.74s), but longer than LightGaussian and MesonGS. In terms of GPU memory consumption, our method requires a maximum of 13.71GiB, lower than HAC++ (16.73GiB) and PCGS (20.53GiB), but slightly higher than LightGaussian and MesonGS.
Furthermore, our method achieves a native ERP rendering speed of 100.5FPS, approximately $2.41\times$ that of MesonGS (41.7FPS), the fastest competing method. These results demonstrate that the proposed method enables more efficient native panoramic rendering with moderate GPU memory consumption.


\subsubsection{Ablation Studies}
We ablate our two core designs, i.e., RD-guided SH capacity reallocation (M1) and spherical weighting (M2).
All variants share the same energy-based SH initialization, and evaluated over the 43 panoramic scenes.
Table~\ref{tab:ablation} reports the Bj\o{}ntegaard Delta Bitrate (BD-BR) \cite{bdbr} results under different configurations.
RD-guided reallocation without spherical weighting achieves \(9.16\%\) bit savings on WS-PSNR, demonstrating its superiority over static energy-based SH assignment. Further incorporating spherical weighting brings an additional bitrate reduction to \(11.02\%\) on WS-PSNR, with consistent gains on LPIPS, V-PSNR and WS-SSIM. The spherical weighting compensates the pixel-sphere distortion mismatch introduced by non-uniform spherical sampling. 
The two components jointly improve the overall RD performance.

\begin{table}[!t]
\centering
\caption{Ablation Study of SH Reallocation (M1) and Spherical Weighting (M2) in terms of BD-BR (\%)}
\label{tab:ablation}
\begin{tabular}{@{}|c|c|c|c|c|c|@{}}
\hline
\makecell{M1} & \makecell{M2} & {WS-PSNR}&{LPIPS}&{V-PSNR}&{WS-SSIM} \\
\hline
$\times$ & $\times$ & 0.00&0.00&0.00&0.00 \\
\hline
$\checkmark$ & $\times$ & -9.16&-8.63&-6.68&-9.10 \\
$\checkmark$ & $\checkmark$ &-11.02&-9.98&-7.85&-10.84 \\
\hline
\end{tabular}
\end{table}

\section{Conclusion}
This work presents the first dedicated compression framework for panoramic 3DGS, where native panoramic rendering characteristics are explicitly considered throughout the compression. We develop an offline closed-loop strategy to reallocate SH capacity under a fixed bit budget, where reversible SH-band swaps are guided by RD metric. To address the inherent sampling bias, we further introduce spherical weighting into the distortion calculation, so that reconstruction errors are measured according to their spherical footprint rather than raw pixels. Evaluations over 43 panoramic scenes demonstrate that our method outperforms existing energy-based allocation schemes and other competing approaches in RD performance.

\bibliographystyle{IEEEtran}
\bibliography{references}

\end{document}